%% file: main.tex
\documentclass[10pt,sigconf,nonacm]{arxivpaper}

\input{cmds}

\title{An In-Depth Look at Satellite Beam Reconfigurations: Insights from Starlink Direct-to-Cell Measurements}
\begin{document}

\author{Jack Baude}
\email{baude022@umn.edu}
\umnaffiliation

\author{Faaiq Bilal}
\email{bilal021@umn.edu}
\umnaffiliation

\author{Rostand A. K. Fezeu}
\email{fezeu001@umn.edu}
\umnaffiliation

\author{Eman Ramadan}
\email{eman@umn.edu}
\umnaffiliation

\author{Zhi-Li Zhang}
\email{zhzhang@umn.edu}
\umnaffiliation

\input{sections/00-abstract-zhili}


\maketitle
\paperlayout

\input{sections/01-introduction-jack}

\input{sections/02-related-work}
\input{sections/03-methodology}
\input{sections/04-evaluation}

\input{sections/05-discussion}

\bibliographystyle{ACM-Reference-Format}
\bibliography{refs}

\end{document}

%% file: cmds.tex
\usepackage{graphicx,booktabs}
\graphicspath{{figs/}}

\usepackage{subcaption}
\DeclareCaptionLabelFormat{panel}{#2)}
\usepackage{xspace}
\usepackage{multirow}
\usepackage[ruled,vlined]{algorithm2e}
\usepackage[normalem]{ulem}
\usepackage{xcolor}
\usepackage{tcolorbox}
\usepackage{wrapfig}
\usepackage{tikz}
\usepackage{placeins}
\usepackage{enumitem}
\newtcolorbox{takeaway}{
    colback=gray!10,
    colframe=gray!10,
    boxrule=0pt,
    arc=6pt,
    left=1pt,
    right=1pt,
    top=1pt,
    bottom=1pt,
    before skip=6pt,
    after skip=6pt
}

\newcommand{\circledlabel}[2]{\tikz[baseline=(char.base)]{
        \node[circle, fill=#1, text=white,
              inner sep=1pt, font=\scriptsize\bfseries]
              (char) {#2};
    }}

\newcommand{\HOII}{\circledlabel{green!50!black}{II}}

\newcommand{\HOIV}{\circledlabel{green!50!black}{IV}}

\newcommand{\RLFone}{\circledlabel{red!75!black}{1}}
\newcommand{\RLFtwo}{\circledlabel{red!75!black}{2}}

\newcommand{\RLFseven}{\circledlabel{green!50!black}{7}}

\makeatletter
\@ACM@balancefalse
\makeatother
\AtBeginDocument{\raggedbottom}

\newcommand{\parhead}[1]{\par\noindent\textbf{#1}}

\newcommand{\paperlayout}{\raggedbottom
\setlength{\textfloatsep}{2pt}
\setlength{\intextsep}{2pt}

\setlength{\floatsep}{2pt}

\setlength{\dbltextfloatsep}{8pt plus 8pt minus 2pt}
\setlength{\dblfloatsep}{6pt plus 2pt minus 2pt}

\setlength{\abovecaptionskip}{3pt}
\setlength{\belowcaptionskip}{3pt}
}

\newcommand{\umnaffiliation}{\affiliation{
    \institution{University of Minnesota}
    \city{Minneapolis}
    \state{Minnesota}
    \country{USA}
  }
}

%% file: sections/00-abstract-zhili.tex
\begin{abstract}
  Satellite Direct-to-Cell (DTC) networks, or non-terrestrial networks (NTNs), extend cellular services to commodity smartphones in areas with no terrestrial cellular coverage. Due to rapidly moving satellites, DTC networks need to perform cell coverage reconfigurations such as 
  switching beams or satellites to maintain coverage of user equipment (UE). Handovers between beams/satellites representing different cells must be handled through the 3GPP-specified mobility management and handover (HO) procedures that are based on UE-initiated, periodic measurement reports of serving and neighboring cell signal strengths.  In this paper, we conduct an in-depth measurement study of Starlink DTC service to uncover the interplay between Starlink beam/satellite reconfigurations and LTE handover procedures used in Starlink DTC service. We find that Starlink DTC's regular coverage reconfigurations (at 15-second intervals) have adverse impacts on service continuity, leading to frequent radio link failures and service disruptions  due to abrupt cell  changes, failed HO events, etc. Our study reveals the incompatibility between Starlink-controlled coverage reconfigurations and LTE UE-initiated HO procedures and sheds light on future directions for improving NTN mobility management.
  
\end{abstract}

%% file: sections/01-introduction-jack.tex
\section{Introduction}
Low Earth Orbit (LEO) satellite communications have emerged as a critical means to expand connectivity to remote and underserved regions. LEO satellite broadband service operators such as SpaceX's Starlink Broadband, Eutelsat OneWeb, and Amazon LEO have brought high-speed Internet service to millions of consumer and enterprise users globally. Several satellite operators, such as SpaceX, AST SpaceMobile, and Lynk Global, are developing satellite \emph{direct-to-cell} (DTC), also known as \emph{direct-to-device} (D2D), networks to bring satellite-based \emph{cellular} service directly to commodity smartphones. In 3GPP parlance, such satellite-based DTC or D2D networks -- whether LEO, MEO (Medium Earth Orbit), or GEO (geostationary) -- are collectively referred to as \emph{non-terrestrial networks} (NTN); 3GPP has been actively drafting specifications for channel models, architectures, and candidate solutions to support NTN services. Terrestrial cellular and NTN integration is expected to be integral to future 6G and next-generation (NextG) cellular service offerings.

Providing (3GPP-compliant) LEO DTC services directly to commodity smartphones poses challenges distinct from those of conventional terrestrial cellular and LEO broadband services. Today's terrestrial cellular networks are organized using fixed cells, each served by a base station, e.g., a 4G eNodeB (eNB) or 5G gNodeB (gNB). In general, base stations are stationary, whereas user equipment (UE) may be mobile, e.g., traveling in a vehicle. Cellular mobility or \emph{handover} (HO) management is designed primarily around this assumption: a UE continually measures signals from serving and neighboring cells and sends measurement reports to its serving eNB/gNB. The network uses these reports to decide when and to which target cell the UE should be handed over (cf.~\S\ref{sec:background}). In contrast, LEO NTN satellites move rapidly across the sky (at approximately 7.7~km/s), resulting in rapidly changing satellite visibility over a given geographical region. Users may be stationary or move much more slowly than LEO satellites. Such rapid movement requires frequent \emph{serving}-satellite changes, as well as adjustments and switching of the serving spot beams (see~\S\ref{sec:background}).

In a LEO broadband service such as Starlink Broadband, satellite or beam switching/handover is simpler because the service is proprietary and the satellite network operator (SNO) controls the satellites, user terminals, and ground stations. This control, together with predictable satellite motion, enables tighter coordination of satellite and beam handovers through proprietary mechanisms. In a LEO NTN, the SNO no longer has control over the UE -- satellite/beam switching must follow existing cellular mobility or HO procedures.
\emph{Are existing measurement-based cellular mobility mechanisms compatible with satellite-driven coverage reconfigurations in providing continuous DTC service to commodity UEs?} While previous works~\cite{liu2026variegated,garciacabeza2026direct} have conducted measurement studies of Starlink DTC service
, this critical question has \emph{not} been explicitly investigated.

In this paper, we conduct a measurement-based study of the interplay between beam and satellite switching and measurement-based LTE handover procedures in Starlink DTC. We ask: \textit{(1)~How does Starlink DTC reconfigure its coverage as satellites move? (2)~How effectively do existing measurement-based LTE handover procedures accommodate these reconfigurations? (3)~Can DTC service maintain uninterrupted connectivity through these changes?} To answer these questions, we use XCAL~\cite{accuverxcal} to capture LTE protocol messages and detailed UE-side logs, including HO configurations, signaling, and radio-link failure (RLF) events. We design a systematic measurement methodology (\S\ref{sec:methodology}) to characterize how DTC coverage reconfigurations affect service continuity and application performance. In particular, we devise a novel method to distinguish intra-satellite beam switching from inter-satellite switching. The key contributions and findings are summarized below.
\begin{itemize}[
    leftmargin=1em,
    itemindent=0pt,
    labelsep=0.5em,
    labelwidth=0.5em,
    nosep
]

    \item We find that Starlink DTC performs beam reconfigurations
    at scheduled 15-second intervals, abruptly changing serving and neighboring cell availability, as manifested by changes in observed Physical Cell IDs (PCIs) (\S\ref{sec:scheduled_reconfiguration}).
    
    \item We show that scheduled beam reconfigurations cause substantial connectivity disruptions, with 85\% of RLFs occurring within one second of a reconfiguration and median user-plane interruptions approaching two seconds (\S\ref{sec:scheduled_reconfiguration}).

    \item We identify limitations imposed by scheduled beam reconfigurations
    on maintaining continuous connectivity. In 13\% of reconfigurations,
    the complete replacement of available cells creates coverage transitions
    that cannot be accommodated by conventional LTE handovers
    (\S\ref{sec:cellular_coordination}).

    \item We find evidence of limited coordination between scheduled
    beam reconfigurations and LTE mobility management, resulting in
    missed handover opportunities and poorly selected handover targets.
    In particular, 64.6\% of RLFs occur despite neighboring cells
    remaining available, while 22\% of RLFs are preceded by
    handovers to short-lived cells
    (\S\ref{sec:cellular_coordination}).
\end{itemize}
To the best of our knowledge, our work provides the first in-depth, measurement-based analysis of Starlink DTC coverage reconfigurations for beam/satellite switching and quantifies their impacts on LTE HO procedures and DTC service continuity.
Our study reveals that scheduled beam reconfigurations and LTE mobility management do not consistently operate in concert to maintain connectivity. In particular, we identify missed handover opportunities and handovers to short-lived cells, demonstrating how mobility decisions that do not account for upcoming changes in cell availability can lead to avoidable connectivity interruptions. These findings highlight the importance of incorporating beam reconfiguration schedules into handover timing and target selection (\S\ref{sec:concl-discuss}).

%% file: sections/02-related-work.tex
\section{Background}
\label{sec:background}
\parhead{Starlink DTC Architecture and Design.}
Starlink's DTC first-generation constellation comprises approximately
640 satellites operating at roughly 360~km altitude.
SpaceX's FCC filings describe independently steerable, Earth-fixed
spot beams that provide cellular coverage over designated geographical
areas~\cite{spacexdtcfcc}.
This operation, known as \textit{quasi-Earth-fixed beamforming},
uses large electronically steered phased arrays to compensate for satellite motion,
allowing a beam to illuminate approximately the same geographical
area for a limited period~\cite{3gpp38821}.
As a satellite moves beyond the region it can serve, coverage must
be transferred to another beam on the same satellite or to a beam
on a different satellite.
These transitions require changes in beam configurations and may
alter the cells available to UEs on the ground.

\begin{figure}[t]
    \centering
    \includegraphics[width=1\linewidth]{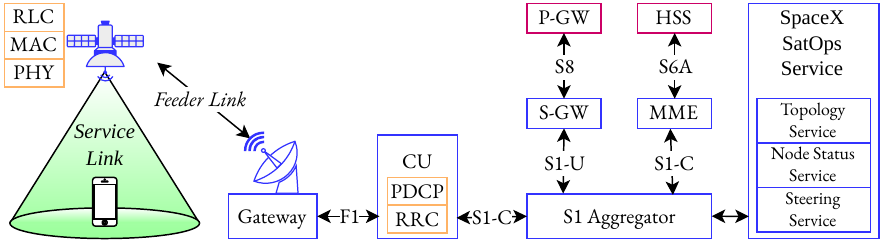}
    \caption{Starlink DTC Architecture}
    \label{split-network}
    \Description{Diagram of the Starlink direct-to-cell network architecture.}
\end{figure}

Recent measurement studies have begun characterizing Starlink DTC's deployment, coverage, and physical-layer characteristics, revealing a split architecture in which the lower LTE protocol layers (PHY, MAC, and RLC) are implemented onboard satellites, while higher-layer functions (PDCP and RRC) reside in a terrestrial centralized unit (CU), which interfaces with the Evolved Packet Core~\cite{garciacabeza2026direct, liu2026variegated}.
Building on top of this, SpaceX patents describe a centralized Satellite Operations Service (SatOps) responsible for coordinating beam steering, resource allocation, and routing across the constellation~\cite{spacexcellmapping}.
Fig.~\ref{split-network} illustrates our combined understanding of Starlink DTC's architecture.

\parhead{Starlink Broadband Scheduled Reconfiguration.}
SpaceX patents describe scheduling satellite and ground-station handovers in advance~\cite{patentscheduledhandover}.
Measurements of Starlink broadband have revealed a globally synchronized 15-second reconfiguration cadence, occurring at seconds 12, 27, 42, and 57 of each minute, associated with handovers and transient performance degradation~\cite{mohan2024multifaceted,laniewski2025mobile,zhao2026demystifyingstarlinknetworkperformance}.
While Starlink broadband uses proprietary terminals with large phased-array antennas, Starlink DTC must provide service to commodity smartphones using standardized LTE protocols.
Furthermore, whether Starlink DTC deploys a similar reconfiguration schedule for its cellular coverage, and what challenges such beam reconfigurations pose for maintaining cellular connectivity and application performance, \textit{remains unknown.}

\parhead{LTE UE Measurement-Driven Mobility.}
While satellite operations determine the placement of cellular beams, LTE mobility management (MM) handles the transfer of UE connections between cells. The UE periodically measures serving and neighboring cell signal strengths and sends measurement reports (MRs), such as Event A3, when a neighbor becomes sufficiently stronger than the serving cell for a configured time-to-trigger (TTT). Based on these reports, the network selects a target cell and commands a handover, after which the UE performs random access (RA) to establish the new connection~\cite{3gpp36331}. Recent work shows that Starlink DTC configures Event A3 to trigger early and repeated reports, allowing handovers to cells with weaker signals than the serving cell~\cite{liu2026variegated}.
Nevertheless, LTE handover RA procedures exhibit high failure rates in LEO satellite networks due to insufficient uplink timing and frequency compensation~\cite{liu2026variegated}. 
While prior work has identified limitations in LTE RA procedures that contribute to handover failures in DTC networks, it remains unclear whether LTE MM can accommodate satellite-driven beam reconfigurations to maintain continuous connectivity as serving and neighboring cells change.

%% file: sections/03-methodology.tex
\section{Motivation \& Methodology}
\label{sec:methodology}
\subsection{Motivation}
\begin{figure}[t]
    \centering
    \includegraphics[width=\linewidth]{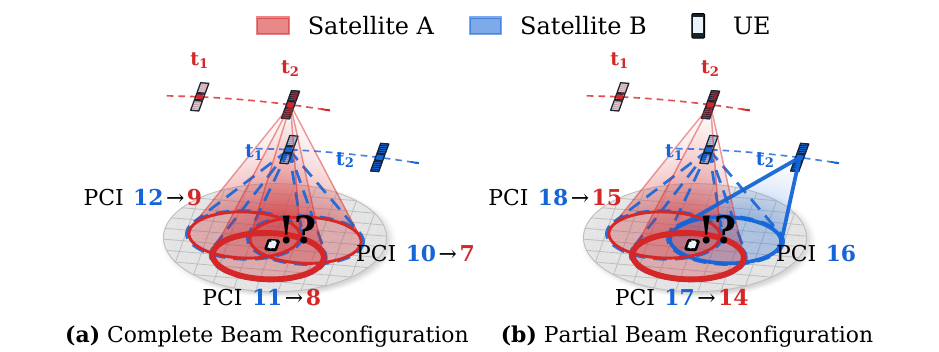}
    \caption{Complete (a) and partial (b) beam reconfiguration around a stationary UE. Dashed and solid outlines show beams at $t_1$ and $t_2$, respectively. PCI arrows indicate changes; red replaces the serving blue cell, while \textnormal{!?} marks a potential connectivity interruption.}
    \label{fig:cell-replacement-cases}
    \Description{Two overlaid-time diagrams of satellite beam reconfiguration. In both, Satellite B initially serves the stationary UE. In the complete coverage reconfiguration panel (a, left), Satellite A takes over all three cells. In the partial coverage reconfiguration panel (b, right), A takes over the serving cell and left neighbor, while the right neighbor remains on B with the same LTE cell and PCI while the replacement red serving cell is emphasized. Black exclamation and question marks beside the UE indicate possible connectivity interruptions in both panels.}
\end{figure}
Satellite beam reconfigurations can rapidly change the beams and Physical Cell IDs (PCIs) available to a UE, without the UE being explicitly informed of these changes.
In particular, serving and neighboring cells may be replaced by cells transmitted through different beams, either on the same satellite or from other satellites.
Meanwhile, LTE mobility management (MM) performs handovers based on UE measurement reports (MRs), as discussed in~\S\ref{sec:background}, without necessarily accounting for upcoming beam reconfigurations. As a result, handover decisions may select cells that are about to disappear or fail to transfer the UE before its serving cell is reconfigured.

In one scenario, illustrated in Fig.~\ref{fig:cell-replacement-cases}a, all PCIs covering a UE may be replaced simultaneously, leaving the UE unable to measure and report the incoming cells before its serving cell disappears.
Without a previously measured handover target, the UE may lose downlink synchronization and experience a connectivity interruption.
Secondly, illustrated in Fig.~\ref{fig:cell-replacement-cases}b, the serving cell may be replaced while a neighboring cell remains available.
Although a handover to a neighboring cell could preserve connectivity, it must be initiated and completed before the serving cell disappears.
If the network does not account for the upcoming reconfiguration, it may miss this handover opportunity, resulting in a connectivity interruption despite clear coverage.

\begin{figure}[t]
    \centering
    \includegraphics[width=\linewidth]{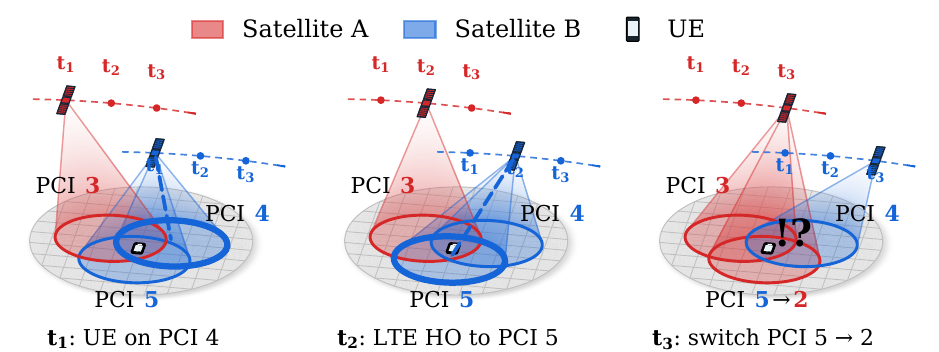}
    \caption{Handover to a short-lived cell. The UE hands over from PCI 4 to PCI 5, which is subsequently replaced by PCI 2 on another satellite. The !? symbol marks a potential connectivity interruption.}
    \label{fig:handover-beam-switch-sequence}
    \Description{Three schematic snapshots with a fixed UE and two satellites advancing along curved trajectories. The first highlights the link from Satellite B to PCI 4; the second highlights a handover to PCI 5 on B. In the third, the footprint serving the UE is replaced by PCI 2 on Satellite A, with a black exclamation and question mark indicating a possible interruption. Satellite A is red, B is blue, and PCI labels appear outside the footprints.}
\end{figure}

A third possibility arises when LTE mobility management selects a handover target based on UE measurement reports, such as Event A3, without accounting for upcoming beam reconfigurations.
The selected cell may be scheduled for replacement shortly afterward, leaving the UE vulnerable to another connectivity interruption.
Figure~\ref{fig:handover-beam-switch-sequence} illustrates this scenario, where the UE hands over from PCI~4 to PCI~5 on Satellite~B, only for PCI~5 to be replaced by PCI~2 on Satellite~A at the next beam reconfiguration.
Together, these scenarios highlight a few critical threats to conventional LTE mobility procedures that rely on measurements of currently available cells, which do not necessarily reflect their future availability.
While the UE lacks advance knowledge of scheduled beam reconfigurations, the satellite network controls these changes and may be able to account for them when making handover decisions.
This raises the question of whether beam reconfigurations and LTE mobility management operate jointly to maintain connectivity, or whether insufficient coordination leads to missed handover opportunities and poorly selected handover targets.

\subsection{Measurement Methodology}
\parhead{Measurement Setup.}
Starlink DTC provides satellite cellular service in the United States through T-Mobile's T-Satellite (TSAT), using a 5~MHz LTE channel in Band~25. 
To characterize Starlink DTC's beam reconfigurations and their impact on connectivity, we collect radio measurements, LTE signaling traces, and network performance measurements. We use Accuver XCAL~\cite{accuverxcal} to capture radio measurements and LTE signaling from two Samsung smartphones. 
To evaluate connectivity and network performance, we conduct experiments using ICMP \texttt{ping} probes at 100\,ms intervals with a 5-second timeout and UDP downlink \texttt{iperf3} traffic at 7\,Mbps. Both experiments communicate with a nearby remote server. Device and server clocks are synchronized using NTP, enabling temporal correlation between LTE signaling events and observed network performance.

\input{sections/measurement-appendix}
We conducted stationary outdoor measurements at rural sites in the
Midwestern United States, within TSAT's coverage area~\cite{tmobile_tsatellite_starlink}.
We selected measurement locations with unobstructed sky views to avoid handovers induced by obstruction-related fading~\cite{zhao2026demystifyingstarlinknetworkperformance}.
Over 2 weeks, we collected 
nearly 30 million cellular messages, capturing 7,773 handover attempts and 2,702 radio link failures (RLF).
Table~\ref{tab:measurement-summary} summarizes our dataset.

\parhead{Identifying Serving Satellites.}
To track changes in Starlink DTC's cellular coverage, we identify the satellites serving each UE. We find a one-to-one mapping between the 20-bit eNodeB identifier extracted from the LTE E-UTRAN Cell Identifier (ECI) and Starlink satellite vehicle numbers. We validate this mapping using CelesTrak two-line element (TLE) data~\cite{celestrak} and SGP4 orbital propagation~\cite{vallado2006sgp4}, confirming that the identified satellites are visible from the UE's location at elevation angles above $20^\circ$.

%% file: sections/measurement-appendix.tex
\label{app:measurement-campaign}
\input{tables/measurement-summary}

%% file: tables/measurement-summary.tex
\begin{table}[t]
\centering
\caption{Measurement campaign summary.}
\label{tab:measurement-summary}
\small
\setlength{\tabcolsep}{4pt}
\begin{tabular}{@{}lr@{}}
\toprule
Measurement dates (UTC) & Mar. 28--29; July 18--31, 2026 \\
Measurement duration & 61.47\,h \\
Cellular diagnostic records & 29.25 million \\
\midrule
Handovers (successful / failed) & 4,050 / 3,723 \\
Radio Link Failures & 2,702 \\
\midrule
Distinct PCIs & 504 \\
Distinct ECIs & 10,155 \\
Unique serving satellites & 626 \\
\bottomrule
\end{tabular}
\end{table}

%% file: sections/04-evaluation.tex
\section{Beam Reconfigurations}
\begin{figure}[!t]
    \centering
    \includegraphics[width=1\linewidth]{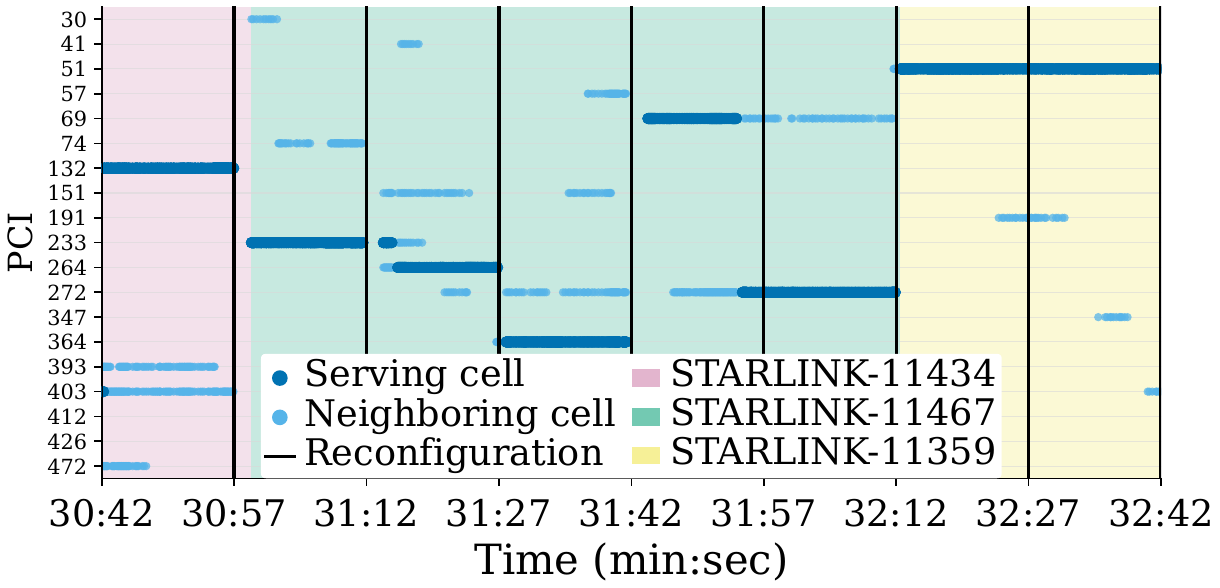}
    \caption{Serving and Neighboring PCIs across Reconfigurations, shaded by serving Satellites.}
    \label{fig:pcis-over-time}
    \Description{Timeline of serving and neighboring cell identities across reconfigurations, shaded by serving satellite.}
\end{figure}
\label{sec:measurement-results}
In this section, we first characterize beam reconfigurations and quantify their impact on  connectivity and network performance (\S\ref{sec:scheduled_reconfiguration}). We then investigate how LTE mobility procedures respond to these reconfigurations, identify limitations that contribute to connectivity disruptions, and assess whether such disruptions could be avoided through improved mobility management (\S\ref{sec:cellular_coordination}).

\subsection{Reconfigurations and Disruptions}
\label{sec:scheduled_reconfiguration}

\parhead{Frequent Cell Reconfigurations.}
We first characterize how frequently Starlink DTC reconfigures its quasi-Earth-fixed beams by tracking changes in serving and neighboring PCIs. Although individual satellites remain visible for an average of 2.2 minutes, PCIs have a much shorter average lifetime of 14.3 seconds. Fig.~\ref{fig:pcis-over-time} illustrates serving and neighboring PCI availability over time, with vertical lines marking Starlink's scheduled reconfiguration times. 
The figure highlights a wide range of PCIs, illustrating the diversity of cell identities observed even over a short period on the same satellite.
However, while individual cells also appear and disappear between these boundaries, changes are more pronounced at scheduled reconfigurations. 
Across our measurements, 13.5\% of reconfigurations replace all serving and neighboring cells, while another 58.0\% remove at least one previously available cell. Notably, 44\% of these reconfigurations occur without a change in the serving satellite, indicating that coverage is frequently reconfigured within the same satellite. Together, these observations show that Starlink dynamically changes which cells provide coverage to a given location, even as the satellites serving that location remain visible. Consequently, the cellular coverage experienced by a stationary UE can change substantially every 15 seconds, independently of whether its serving satellite changes.

\begin{figure}[!t]
    \centering
    \includegraphics[width=1\linewidth]{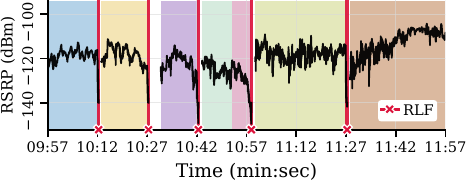}
    \caption{Serving Cell RSRP and RLFs. Colors represent unique PCIs}
    \label{fig:pci-rsrp}
    \Description{Serving-cell signal strength and radio-link failures near scheduled reconfiguration boundaries.}
\end{figure}
\begin{figure}[t]
    \centering
    \captionsetup[subfigure]{skip=1pt}
       \begin{subfigure}[t]{0.49\columnwidth}
        \centering
        \includegraphics[width=\linewidth]{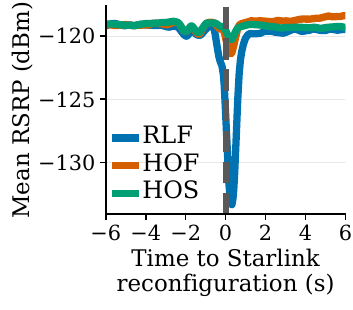}
        \caption{RSRP by RLF, HOF, HOS}
        \label{fig:reconfiguration-rsrp}
    \end{subfigure}
    \begin{subfigure}[t]{0.49\columnwidth}
        \centering
        \includegraphics[width=\linewidth]{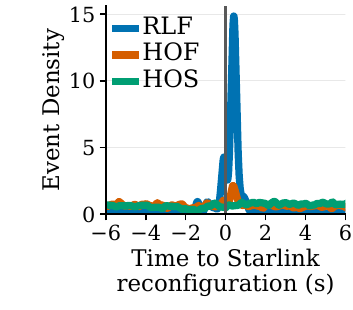}
        \caption{RLF, HOF, HOS density}
        \label{fig:reconfiguration-event-timing}
    \end{subfigure}\hfill
    \captionsetup{skip=0pt}
    \caption{Mean RSRP and Event Density relative to reconfiguration time}
    \label{fig:reconfiguration-boundary}
    \vspace{-0.1in}
    \Description{Mobility event likelihood and serving-cell RSRP
    relative to scheduled reconfiguration boundaries.}
\end{figure}

\newpage
\parhead{Reconfiguration-Induced Radio Link Failures.}
Abrupt changes in cell availability, however, can cause the serving cell to be effectively turned off before handover initiation or completion, leading to loss of downlink synchronization and potentially an RLF. Fig.~\ref{fig:pci-rsrp} illustrates this behavior, showing sharp drops in serving-cell RSRP near scheduled reconfigurations, followed by RLFs. Different colors distinguish serving PCIs, while markers indicate RLF events. To determine whether this behavior is systematic, we examine serving-cell RSRP and the timing of mobility events relative to reconfiguration boundaries. Fig.~\ref{fig:reconfiguration-rsrp} shows that RLFs are associated with an abrupt RSRP drop to $-135$~dBm immediately after reconfiguration, whereas RSRP remains relatively stable for successful handovers (HOS) and handover failures (HOF). Consistent with the loss of the serving cell, Fig.~\ref{fig:reconfiguration-event-timing} shows that RLFs cluster strongly around reconfigurations, while HOS and HOF events are more evenly distributed over time, consistent with conventional LTE handovers driven by UE signal-strength measurements rather than scheduled beam reconfigurations. In particular, 85\% of RLFs occur within $\pm 1$~second of a scheduled reconfiguration, and one in five reconfigurations results in an RLF. We further verify that these RLFs are not caused by serving satellites moving out of the UE's field of view, but instead occur while the satellites remain visible. These findings demonstrate that scheduled beam reconfigurations are the largest source of RLFs.

\begin{figure}[t]
    \centering
    \begin{minipage}{0.49\columnwidth}
        \centering
        \includegraphics[width=\linewidth]{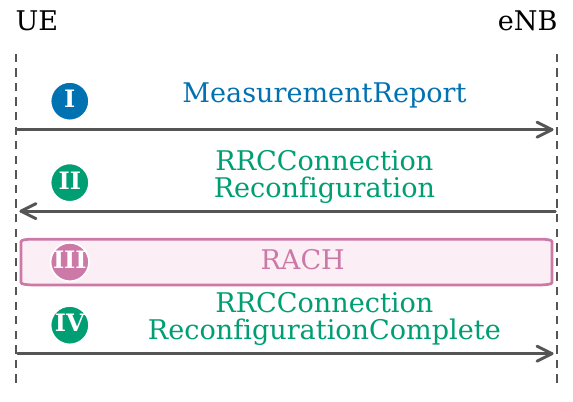}
        \caption*{(a) Handover}
    \end{minipage}
    \hfill
    \begin{minipage}{0.49\columnwidth}
        \centering
        \includegraphics[width=\linewidth]{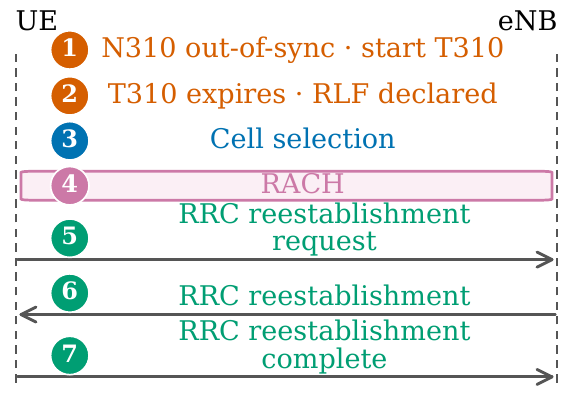}
        \caption*{(b) Radio Link Failure}
    \end{minipage}
    \vspace{-0.1in}
    \caption{LTE control plane procedures}
    \label{fig:mobility-procedures}
    \Description{Signaling diagrams of LTE handover and radio-link failure recovery.}
\end{figure}

\parhead{Prolonged Connectivity Interruptions.}
We compare control-plane recovery times and user-plane interruptions for HOS, HOF, and RLFs. Fig.~\ref{fig:mobility-procedures} shows the procedures and timing intervals. HOS duration spans from the handover command (\HOII) to handover completion (\HOIV), while HOF duration extends from the handover command (\HOII) through successful connection recovery, including unsuccessful recovery attempts. RLF duration begins at the first out-of-sync (OOS) indication (\RLFone) and ends upon successful RRC re-establishment or new connection setup (\RLFseven), also including unsuccessful recovery attempts. In LTE, the UE starts timer \(T310\) after \(N310\) consecutive OOS indications and declares an RLF if synchronization is not restored before timer expiration~\cite{3gpp36133,3gpp36331}. Starlink DTC configures \(N310=6\) and \(T310=200\)~ms, compared with \(N310=10\) and \(T310=2000\)~ms reported for terrestrial LTE~\cite{liu2026variegated}. Starting the RLF interval at the first OOS indication (\RLFone), rather than RLF declaration (\RLFtwo), therefore captures both failure detection and connection recovery.

\begin{figure}[!t]
    \centering
    \captionsetup[subfigure]{skip=1pt}
    \begin{subfigure}[t]{0.49\columnwidth}
        \centering
        \includegraphics[width=\linewidth]{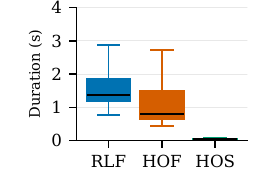}
        \caption{Control-plane duration}
        \label{fig:control-plane-duration}
    \end{subfigure}\hfill
    \begin{subfigure}[t]{0.49\columnwidth}
        \centering
        \includegraphics[width=\linewidth]{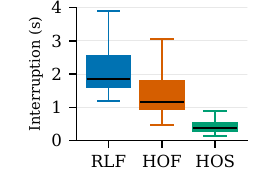}
        \caption{User-plane interruption}
        \label{fig:user-plane-interruption}
    \end{subfigure}
    \captionsetup{skip=0pt}
    \caption{Control-plane duration and user-plane interruption for RLF, HOF, and HOS.}
    \label{fig:application_outage}
    \label{fig:reconfiguration-performance}
        \Description{Two equally sized vertical box plots show control-plane durations on the left and user-plane interruptions, measured as successful-ping reply gaps spanning mobility events, on the right. Both use a 0 to 4 second vertical scale. RLF is blue, HOF orange, and HOS green.}
\end{figure}

Fig.~\ref{fig:control-plane-duration} compares control-plane durations across the three event types HOS, HOF, and RLFs. Notably, 47.9\% of handover attempts fail, consistent with the uplink Doppler and timing-advance compensation limitations discussed in \S\ref{sec:background}. Successful handovers have a median duration of 43~ms, compared with 794~ms for HOF (18.5$\times$ longer) and 1.230~s for RLF (28.6$\times$ longer). RLFs incur additional delay because the UE must first detect and declare the loss of synchronization before initiating connection recovery. 
These delays also prolong user-plane interruptions. Fig.~\ref{fig:user-plane-interruption} measures the time between the last successful packet reception before an event and the first afterward. Median interruptions increase from 389~ms for HOS to 1.168~s for HOF and 1.848~s for RLF, representing 3.0$\times$ and 4.7$\times$ increases, respectively. These results highlight the cost of reconfiguration-induced RLFs, which require connection recovery rather than a handover, prolonging user-plane interruptions by nearly fivefold.

\subsection{LTE Mobility Management Limitations}
\label{sec:cellular_coordination}

Our measurements in \S\ref{sec:scheduled_reconfiguration} show that scheduled beam reconfigurations can trigger radio link failures (RLFs) and prolonged connectivity interruptions. We now investigate whether beam reconfigurations and LTE mobility management are coordinated to maintain connectivity, and to what extent the observed disruptions could have been avoided. We identify two potential challenges. First, simultaneous replacement of serving and neighboring cells may leave insufficient time for the UE to measure and report newly available cells and complete a handover before losing connectivity. Second, even when neighboring cells remain available, handover decisions may fail to account for upcoming changes in cell availability, resulting in missed handover opportunities or handovers to short-lived cells. We examine three cases to assess how these challenges manifest in practice and identify potential gaps in coordination between beam scheduling and LTE mobility management.
\begin{figure}[t]
    \centering
    \includegraphics[width=\linewidth]{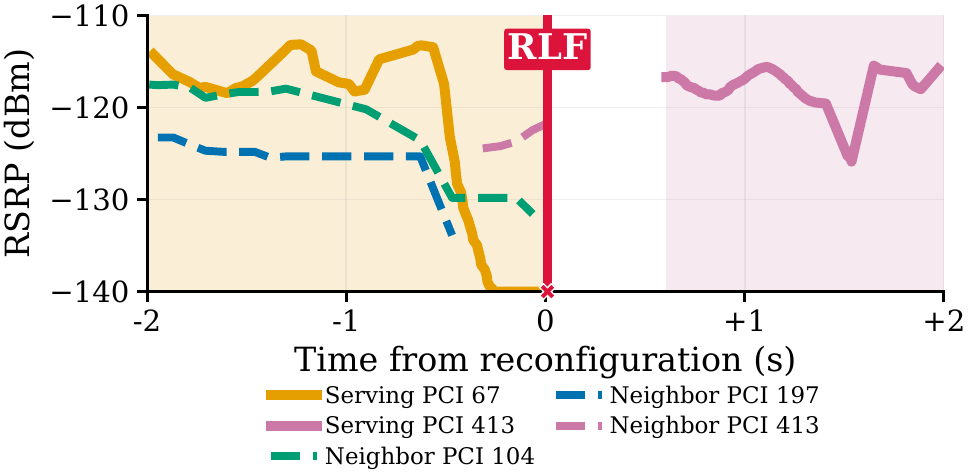}
    \caption{Serving and neighboring cell RSRP during complete cell-set replacement resulting in RLF.}
    \label{fig:rlf-round3-event19-scheduled}
    \Description{Signal-strength timeline of an intra-satellite radio-link failure near a scheduled reconfiguration.}
\end{figure}

\FloatBarrier
\parhead{Complete Beam Reconfiguration.}
In 13\% of scheduled reconfigurations, all PCIs
available to the UE are replaced, leaving no measured
cell as a handover target.
Fig.~\ref{fig:rlf-round3-event19-scheduled} shows this
event, where serving and neighboring RSRP abruptly drops and a new cell appears soon after.
Despite frequent, early measurement reporting, the serving
cell disappears before a handover can start or finish.
Overall, 60\% of complete cell replacements
coincide with an RLF.
Mitigating these disruptions would require
modifying beam reconfigurations to maintain at least one
suitable cell across reconfigurations, allowing the UE to hand
over before its serving cell disappears.

\begin{figure}[!t]
    \centering
    \includegraphics[width=1\linewidth]{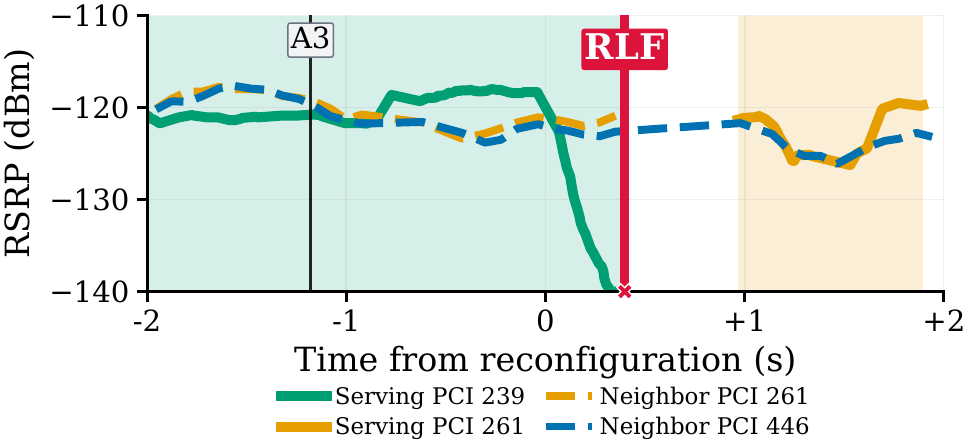}
    \caption{Missed handover opportunity to avoid serving cell drop because of reconfiguration}
    \label{fig:serving-cell-drop-neighbors-remain-rlf-event-window}
    \Description{Signal-strength timeline showing the serving cell disappearing while neighboring cells remain.}
\end{figure}

\parhead{Missed Handover Opportunities.}
Unlike complete cell replacements, 15\% of scheduled reconfigurations replace the serving cell while retaining one or more neighboring cells, creating an opportunity to hand over before the serving cell disappears. Nevertheless, 64.6\% of RLFs occur even when neighboring cells remain detectable. Among these failures, 36.3\% are preceded by an A3 measurement report identifying a retained neighboring cell before the UE's first out-of-sync (OOS) indication.
Fig.~\ref{fig:serving-cell-drop-neighbors-remain-rlf-event-window} illustrates such a case. The UE transmits an A3 measurement report approximately one second before the scheduled reconfiguration, but no handover is initiated. After the reconfiguration, the serving-cell RSRP drops sharply, triggering an RLF despite two neighboring cells maintaining relatively stable signal strengths. This suggests a missed handover opportunity: by accounting for upcoming beam reconfigurations, the network's radio resource management (RRM) could potentially initiate a handover to a suitable neighboring cell before the serving cell disappears, preventing the RLF.

\begin{figure}[!tb]
    \centering
    \includegraphics[width=1\linewidth]{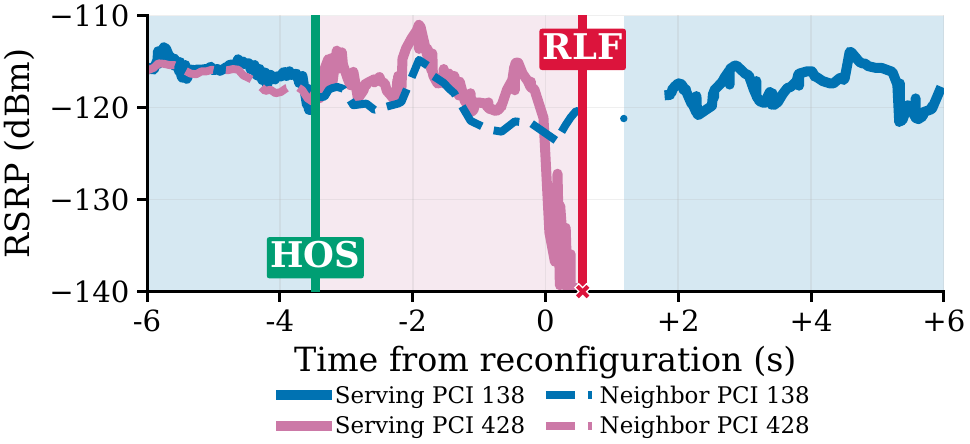}
    \caption{Handover to a short-lived cell}
    \label{fig:reconfiguration-handover}
    \Description{Timeline of a handover to a cell that disappears shortly afterward.}
\end{figure}

\parhead{Handover to Short-Lived Cells.}
Even when handovers succeed, target-cell selection may not account for upcoming scheduled reconfigurations. Fig.~\ref{fig:reconfiguration-handover} illustrates a successful handover to a cell that disappears at the next reconfiguration boundary, despite other neighboring cells offering comparable RSRP and longer remaining availability. We find that 22\% of RLFs are preceded by handovers to short-lived cells that disappear at the next scheduled reconfiguration. In contrast, only 13\% of completed handovers move the UE away from a serving cell scheduled for removal at the next reconfiguration boundary, potentially preventing an RLF. Selecting a neighboring cell expected to remain available could reduce unnecessary cell transitions and subsequent RLFs without substantially compromising signal strength. Together with the preceding cases, these findings suggest a lack of coordination between scheduled beam reconfigurations and LTE mobility management, contributing to the connectivity disruptions quantified in \S\ref{sec:scheduled_reconfiguration}.

%% file: sections/05-discussion.tex
\section{Conclusion and Discussion}
\label{sec:concl-discuss}
\label{sec:conclusion}
We have conducted -- to the best of our knowledge -- the first measurement-based, in-depth analysis of the interplay between Starlink beam/satellite reconfigurations and LTE handover procedures used in Starlink DTC service. We find that Starlink DTC performs regular coverage reconfigurations at 15-second intervals, which often lead to abrupt cell changes as signified by changes in physical cell identities. As such, this can adversely affect service continuity, leading to frequent radio link failures, incomplete HO events, and other issues. Our study reveals the incompatibility of existing Starlink-controlled coverage reconfigurations and UE-initiated LTE HO procedures used in Starlink DTC.

Our work sheds light on potential directions for improving today's DTC service and future NTN mobility management to minimize service disruptions. For example, in~\S\ref{sec:cellular_coordination} we have pointed out missed opportunities for successful HOs. However, better coordination between SNO-controlled beam/satellite switching and UE-initiated HO procedures is needed; realizing this potential requires changes in existing HO procedures.
3GPP has anticipated some of these issues, and in its 5G NR NTN specifications several new mechanisms have been introduced. For example, Release~17 supports conditional handover (CHO), allowing UEs to execute previously prepared handovers without waiting for a new network command~\cite{3gpp38331,3gpp38300}. However, CHO will need to be synchronized with scheduled beam reconfigurations to ensure that prepared target cells are available when the handover is executed. Moreover, Release~18 introduces \textit{satellite switching with re-synchronization}, allowing successive satellites to use the same PCI without an RRC handover~\cite{3gpp21918}. However, our observations show that PCIs may change frequently, potentially limiting the applicability of this mechanism.
The effectiveness of these new mechanisms in addressing the issues arising from scheduled beam reconfigurations has yet to be studied.

Future work should explore integrating satellite beam schedules into cellular mobility decisions and identifying the required information exchange. This requires NTN testbeds that jointly capture beam reconfigurations and mobility procedures, which existing platforms~\cite{liu2026variegated,anand2025mosaic,chamorro2026serenade,lai2023starrynet} do not fully support, to evaluate improved mobility and broader application support.

%% file: refs.bib
@article{liu2026variegated,
  author  = {Wei Liu and Jingyi Lan and Yuanjie Li and Bowen Sun and Yekai Dong and Yufeng Wang and Hewu Li and Qian Wu and Zeqi Lai and Jun Liu},
  title   = {A Variegated Look at Direct-to-Cell Satellites in the Wild},
  journal = {Proceedings of the ACM on Measurement and Analysis of Computing Systems},
  volume  = {10},
  number  = {1},
  pages   = {1--25},
  year    = {2026},
  month   = mar,
  doi     = {10.1145/3788086},
  publisher = {Association for Computing Machinery}
}

@article{garciacabeza2026direct,
  author  = {Jorge Garcia-Cabeza and Javier Albert-Smet and Zoraida Frias and Luis Mendo and Santiago Andr{\'e}s Azcoitia and Eduardo Yraola},
  title   = {Direct-to-Cell: A First Look into Starlink's Direct Satellite-to-Device Radio Access Network through Crowdsourced Measurements},
  journal = {IEEE Communications Magazine},
  volume  = {64},
  number  = {6},
  pages   = {52--58},
  year    = {2026},
  month   = jun,
  doi     = {10.1109/MCOM.001.2500350}
}

@misc{patentscheduledhandover,
  author       = {Chen, Chen and Chikulaev, Pavel and Ziuzin, Sergii and Sacks, David and Worters, Peter J. and Purohit, Darshan and Dandekar, Yashodhan and Skuratovich, Vladimir and Pushkin, Andrei and Barber, Phillip E.},
  title        = {Low Latency Schedule-Driven Handovers},
  howpublished = {US Patent 11,949,496 B1},
  year         = {2024},
  url          = {https://patents.google.com/patent/US11949496B1}
}

@misc{accuverxcal,
  author       = {{Accuver}},
  title        = {{XCAL}: Network Optimization and Drive Test Tool},
  year         = {2026},
  howpublished = {\url{https://www.accuver.com/products/network-optimization/XCAL}},
  note         = {Accessed 2026-05-20}
}

@misc{celestrak,
  author       = {Kelso, T. S.},
  title        = {{CelesTrak}},
  year         = {2026},
  howpublished = {\url{http://www.celestrak.org/}},
  note         = {Accessed 2026-05-20}
}

@inproceedings{vallado2006sgp4,
  address = {Reston, VA, USA},
  numpages = {88},
  author    = {Vallado, David A. and Crawford, Paul and
               Hujsak, Richard and Kelso, T. S.},
  title     = {Revisiting Spacetrack Report \#3},
  booktitle = {AIAA/AAS Astrodynamics Specialist Conference and Exhibit},
  year      = {2006},
  doi       = {10.2514/6.2006-6753},
  publisher = {American Institute of Aeronautics and Astronautics}
}

@misc{tmobile_tsatellite_starlink,
  author       = {{T-Mobile}},
  title        = {{T-Satellite with Starlink: Direct to Cell Satellite Phone Service}},
  howpublished = {\url{https://www.t-mobile.com/coverage/satellite-phone-service}},
  year         = {2026},
  note         = {Accessed: 2026-06-02}
}

@misc{zhao2026demystifyingstarlinknetworkperformance,
      title={Demystifying Starlink Network Performance under Vehicular Mobility with Dynamic Beam Switching}, 
      author={Jinwei Zhao and Jack Baude and Ali Ahangarpour and Vaibhava Krishna Devulapalli and Sree Ganesh Lalitaditya Divakarla and Zhi-Li Zhang and Jianping Pan},
      year={2026},
      eprint={2601.13790},
      archivePrefix={arXiv},
      primaryClass={cs.NI},
      url={https://arxiv.org/abs/2601.13790}, 
}

@inproceedings{mohan2024multifaceted,
  address = {New York, NY, USA},
  pages = {2723--2734},
 author = {Nitinder Mohan and Andrew E. Ferguson and Hendrik Cech and Rohan Bose and Prakita Rayyan Renatin and Mahesh K. Marina and J{\"o}rg Ott},
 title = {A Multifaceted Look at {Starlink} Performance},
 booktitle = {Proceedings of the ACM Web Conference 2024},
 year = {2024},
 publisher = {Association for Computing Machinery},
 doi = {10.1145/3589334.3645328},
 url = {https://www.nitindermohan.com/documents/2024/pubs/starlinkWWW2024.pdf}
}

@article{laniewski2025mobile,
 author = {Dominic Laniewski and Eric Lanfer and Nils Aschenbruck},
 title = {Measuring Mobile {Starlink} Performance: A Comprehensive Look},
 journal = {IEEE Open Journal of the Communications Society},
 volume = {6},
 pages = {1266--1283},
 year = {2025},
 doi = {10.1109/OJCOMS.2025.3539836}
}

@misc{spacexcellmapping,
 author = {Brian Dunn and Owen Chiaventone},
 title = {Systems and methods for mapping geographic sub-areas to satellite-based base station platforms in a cellular network},
 howpublished = {US Patent 12,542,605 B1},
 year = {2026},
 month = feb,
 note = {Granted February 3, 2026. Assignee: Space Exploration Technologies Corp.},
 url = {https://patents.google.com/patent/US12542605B1/en}
}

@misc{3gpp38300,
 author = {{3GPP}},
 title = {{NR}; {NR} and {NG-RAN} Overall Description; Stage-2},
 howpublished = {TS 38.300, version 19.2.0, Release 19},
 year = {2026},
 url = {https://www.etsi.org/deliver/etsi_ts/138300_138399/138300/19.02.00_60/ts_138300v190200p.pdf}
}

@misc{3gpp38821,
 author = {{3GPP}},
 title = {Solutions for {NR} to support {Non-Terrestrial Networks (NTN)}},
 howpublished = {TR 38.821, version 16.0.0, Release 16},
 year = {2019},
 url = {https://atisorg.s3.amazonaws.com/archive/3gpp-documents/Rel16/ATIS.3GPP.38.821.V1600.pdf}
}

@misc{3gpp36331,
  author = {{3GPP}},
  title = {{TS 36.331: Evolved Universal Terrestrial Radio Access (E-UTRA); Radio Resource Control (RRC); Protocol Specification}},
  year = {2023}, note = {Version 17.6.0},
  url = {https://www.etsi.org/deliver/etsi_ts/136300_136399/136331/17.06.00_60/ts_136331v170600p.pdf}
}

@misc{3gpp21918,
 author = {{3GPP}},
 title = {Release 18 Description; Summary of Rel-18 Work Items},
 howpublished = {TR 21.918, version 18.0.0, Release 18},
 year = {2025},
 url = {https://www.etsi.org/deliver/etsi_tr/121900_121999/121918/18.00.00_60/tr_121918v180000p.pdf}
}

@techreport{3gpp36133,
  author      = {{3GPP}},
  title       = {{Evolved Universal Terrestrial Radio Access (E-UTRA);
                  Requirements for Support of Radio Resource Management}},
  institution = {3rd Generation Partnership Project},
  type        = {Technical Specification},
  number      = {TS 36.133},
  year        = {2025},
  note        = {Release 17, Version 17.15.0, Section 7.6},
  url         = {https://www.etsi.org/deliver/etsi_ts/136100_136199/136133/17.15.00_60/ts_136133v171500p.pdf}
}

@techreport{spacexdtcfcc,
  author      = {{Space Exploration Holdings, LLC}},
  title       = {{SpaceX Gen2 Direct-to-Cellular System:
                  Technical Information to Supplement Schedule S}},
  institution = {Federal Communications Commission},
  year        = {2023},
  month       = feb,
  number      = {SAT-MOD-20230207-00021},
  url         = {https://cdn.arstechnica.net/wp-content/uploads/2023/05/SpaceX-T-Mobile-Technical-Narrative.pdf},
  note        = {Attachment A, p. 4}
}

@inproceedings{anand2025mosaic,
  address = {New York, NY, USA},
  title     = {{MOSAIC}: Piecing Together 5G and LEOs
               for NTN Integration Experimentation},
  author    = {Anand, Revika and Austin, Edward and
               Rotsos, Charalampos and Smith, Paul and
               Race, Nicholas},
  booktitle = {Proceedings of the 2025 3rd Workshop on
               LEO Networking and Communication (LEO-NET '25)},
  pages     = {50--56},
  year      = {2025},
  publisher = {ACM},
  doi       = {10.1145/3748749.3749091},
  url       = {https://doi.org/10.1145/3748749.3749091}
}

@inproceedings{chamorro2026serenade,
  address = {New York, NY, USA},
  title     = {{SERENADE}: A Digital Twin Emulator for
               LEO Satellite Networking At-Scale},
  author    = {Chamorro Martinez, Roberto and
               Matson, N. Cameron and
               Sundaresan, Karthikeyan},
  booktitle = {Proceedings of the 2026 ACM/IEEE International
               Conference on Embedded Artificial Intelligence
               and Sensing Systems (SenSys '26)},
  pages     = {704--717},
  year      = {2026},
  publisher = {ACM},
  doi       = {10.1145/3774906.3802777},
  url       = {https://doi.org/10.1145/3774906.3802777}
}

@inproceedings{lai2023starrynet,
  address = {Berkeley, CA, USA},
  title     = {{StarryNet}: Empowering Researchers to Evaluate
               Futuristic Integrated Space and Terrestrial Networks},
  author    = {Lai, Zeqi and Li, Hewu and Deng, Yangtao and
               Wu, Qian and Liu, Jun and Li, Yuanjie and
               Li, Jihao and Liu, Lixin and Liu, Weisen and
               Wu, Jianping},
  booktitle = {20th USENIX Symposium on Networked Systems
               Design and Implementation (NSDI '23)},
  pages     = {1309--1324},
  year      = {2023},
  publisher = {USENIX Association},
  url       = {https://www.usenix.org/conference/nsdi23/presentation/lai-zeqi}
}

@misc{3gpp38331,
  author = {{3GPP}},
  title = {{NR; Radio Resource Control (RRC); Protocol Specification}},
  howpublished = {TS 38.331, version 17.6.0, Release 17},
  year = {2023},
  url = {https://www.etsi.org/deliver/etsi_ts/138300_138399/138331/17.06.00_60/ts_138331v170600p.pdf}
}
